\documentclass[aps,amsmath,amssymb,prc,twosides,twocolumn,floats,superscriptaddress]{revtex4-2}

\usepackage{graphicx} % Required for inserting images
\usepackage[utf8]{inputenc}
\usepackage[english]{babel}
\usepackage[shortlabels]{enumitem}
\usepackage{bm}
\usepackage{float}
\usepackage{tabularx}
\usepackage{array}
\usepackage[dvipsnames]{xcolor}
\usepackage{hyperref}

\usepackage{multirow}
\usepackage{longtable}
\usepackage{dcolumn}
\newcolumntype{d}{D{.}{.}{-1}}
\usepackage{setspace}
\usepackage{threeparttable}
\usepackage{tabularx}
\usepackage[symbol*]{footmisc}
\DefineFNsymbolsTM{myfnsymbols}{% def. from footmisc.sty "bringhurst" symbols
  \textasteriskcentered *
  \textdagger    \dagger
  \textdaggerdbl \ddagger
  \textsection   \mathsection
  \textbardbl    \|%
  \textparagraph \mathparagraph
}%
\setfnsymbol{myfnsymbols}

\usepackage{siunitx}
\newcommand{\nuc}[2]{\hbox{$^{#1}$#2}}

\usepackage{gensymb}
\usepackage{mathtools}

\begin{document}

\title{Phonon structure of low-lying $1^-$ states in semi-magic $^{50}$Ti}

\author{B. Kelly}
\email[Present address: Los Alamos National Laboratory, Los Alamos, NM 87545, USA; ]{bkelly4@fsu.edu}
\affiliation{Department of Physics, Florida State University, Tallahassee, Florida 32306, USA}

\author{M. Spieker}
 \email{Contact author: mspieker@fsu.edu}
\affiliation{Department of Physics, Florida State University, Tallahassee, Florida 32306, USA}

\author{U. Friman-Gayer}
\affiliation{Department of Physics, Institute for Nuclear Physics, Technische Universit{\"a}t Darmstadt, 64289 Darmstadt, Germany}

\author{E. Litvinova}
\affiliation{Department of Physics, Western Michigan University, Kalamazoo, Michigan 49008, USA}

\author{N. Tsoneva}
\affiliation{Extreme Light Infrastructure Nuclear Physics (ELI-NP), ``Horia Hulubei'' National Institute for R\&D in Physics
and Nuclear Engineering (IFIN-HH), 077125 Bucharest-Magurele, Romania}

 \author{L.T. Baby}
\affiliation{Department of Physics, Florida State University, Tallahassee, Florida 32306, USA}

\author{T. Beck}
\email[Present address: KU Leuven, Instituut voor Kern- en Stralingsfysica, Celestijnenlaan 200d, 3001 Leuven, Belgium]{}
\affiliation{Department of Physics, Institute for Nuclear Physics, Technische Universit{\"a}t Darmstadt, 64289 Darmstadt, Germany}

 \author{A.L. Conley}
\affiliation{Department of Physics, Florida State University, Tallahassee, Florida 32306, USA}

\author{S. W. Finch}
\affiliation{Department of Physics, Duke University, Durham, North Carolina 27708-0308, USA}
\affiliation{Triangle Universities Nuclear Laboratory, Durham, North Carolina 27708-0308, USA}

\author{J. Isaak}
\affiliation{Department of Physics, Institute for Nuclear Physics, Technische Universit{\"a}t Darmstadt, 64289 Darmstadt, Germany}

\author{Krishi Chayan}
\email[Previously published under the name of ``Krishichayan''.]{}
\affiliation{Department of Physics, Duke University, Durham, North Carolina 27708-0308, USA}
\affiliation{Triangle Universities Nuclear Laboratory, Durham, North Carolina 27708-0308, USA}

\author{H. Pai}
\email[Present address: Extreme Light Infrastructure Nuclear Physics (ELI-NP), ``Horia Hulubei'' National Institute for R\&D in Physics and Nuclear Engineering (IFIN-HH), 077125 Bucharest-Magurele, Romania]{}
\affiliation{Department of Physics, Institute for Nuclear Physics, Technische Universit{\"a}t Darmstadt, 64289 Darmstadt, Germany}

\author{N. Pietralla}
\affiliation{Department of Physics, Institute for Nuclear Physics, Technische Universit{\"a}t Darmstadt, 64289 Darmstadt, Germany}

\author{D. Savran}
\affiliation{GSI Helmholtzzentrum f{\"u}r Schwerionenforschung GmbH, 64291 Darmstadt, Germany}

\author{W. Tornow}
\affiliation{Department of Physics, Duke University, Durham, North Carolina 27708-0308, USA}
\affiliation{Triangle Universities Nuclear Laboratory, Durham, North Carolina 27708-0308, USA}

\author{V. Werner}
\affiliation{Department of Physics, Institute for Nuclear Physics, Technische Universit{\"a}t Darmstadt, 64289 Darmstadt, Germany}

\date{\today}

\begin{abstract}

{Data from one-neutron transfer $(d,p)$ and real-photon scattering $(\gamma,\gamma')$ experiments were combined with previously reported data from inelastic electron scattering to investigate the microscopic origin of low-lying electric dipole, $E1$, strength in the semi-magic nucleus \nuc{50}{Ti}. The extracted $(d,p)$ spectroscopic factors and isovector $B(E1)$ strengths were compared to predictions made with the energy-density functional plus quasiparticle-phonon model theory (EQPM) and the relativistic equation of motion method (REOM$^3$). The detailed comparison suggests that most low-lying $1^-$ states of \nuc{50}{Ti} are not simple neutron single-particle states and that the one-particle-one-hole configurations probed in the $(d,p)$ reaction contribute only in a minor way to the overall $B(E1)$ strength. In contrast to heavier nuclei like \nuc{120}{Sn} and \nuc{208}{Pb}, the weights of complex configurations in the states' wavefunctions, predicted by the two theoretical models, appear to be much larger for the low-lying $1^-$ states. The results obtained in this letter suggest that the microscopic structure of the low-lying $E1$ strength is not universal. Instead, it appears to change with the location on the nuclear chart and, more generally, to depend on nuclear shell structure.}

\end{abstract}


\maketitle

{\it Introduction.} Around the nucleon-separation thresholds, soft resonances of electric monopole and dipole character, $E0$ and $E1$, were predicted to occur in neutron-rich nuclei \cite{Chu15a, Gar18a, Lan23a}. Especially the soft $E1$ resonances have received a lot of attention over the last three decades, partly because of their implications for the nuclear equation of state \cite{Pie06a, Kli07a, Car10a, Bar12a, Roc18a, Pie21a}, which is also relevant for the description of neutron stars \cite{Ste05a, Hor14a, Lat23a}, and their implications for nucleosynthesis processes including the $r$ process \cite{Lit09a, Tso15a, Ton17a, Lar19a, Cow21a, Mar24a}.

In the lightest nuclei, the soft $E1$ mode is believed to be caused by the oscillation of the halo neutrons against the core. Experimental evidence for a soft isoscalar $E1$ mode was reported for, {\it e.g.}, the two-neutron halo nuclei \nuc{11}{Li}\,\cite{Kan15a, Tan17a} and \nuc{10}{Be}\,\cite{Che25a}. In heavier, neutron-rich nuclei, the origin of the soft $E1$ mode, often referred to as a pygmy dipole resonance (PDR), as well as its isospin character are still controversially discussed though\,\cite{Paar07a, Sav13a, Bra15a, Bra19a, aum19a, Lan23a, Zil23a}. Experimentally, low-lying $E1$ strength was observed in several medium-mass to heavy nuclei, including stable and rare isotopes, and by using isovector and isoscalar probes that excited the associated $J^{\pi} = 1^-$ states of even-even nuclei\,\cite{Sav13a, Bra19a, Zil23a}. Nuclei with significant neutron excess are expected to develop a neutron skin rather than a neutron halo\,\cite{Kor13a}. The PREX and CREX experiments at Jefferson Lab have provided evidence for the existence of this neutron skin in \nuc{208}{Pb}\,\cite{prex2} and \nuc{48}{Ca}\,\cite{crex}. Theoretical studies suggested earlier that the oscillation of this neutron skin against the remaining core could be the origin of the additional, low-lying $E1$ strength in heavier nuclei\,\cite{Paar07a, Lan23a}. However, this macroscopic interpretation has been challenged and other possible generating mechanisms like a toroidal mode have been proposed since\,\cite{Neu24a}. 

In general, large model dependencies are observed for predictions of the low-lying isovector $E1$ strength that also complicate our ability to reliably quantify the impact this strength might have on nucleosynthesis processes. Some of the observed model dependencies were traced back to cancellation effects between the different isovector $E1$ matrix elements at the one-particle-one-hole (1p-1h) level, and an apparently non-trivial dependence on the associated single-particle structure of the $1^-$ states \,\cite{Roc12a, Bra19a, Spi20a, Lan23a}. It has been predicted that the low-lying $E1$ strength can stagnate \cite{Lit16a} or increase \cite{Ina13a} depending on which orbitals the excess neutrons occupy and which orbitals are vacant above the Fermi surface.

The microscopic structure of the low-lying $1^-$ states, including their single-particle structure, remains a controversial topic \cite{Lan23a, Spi20a, Wei21a, Spi23a, Spi25b}. Many models predict that their wavefunctions are dominated by 1p-1h excitations of the excess neutrons in the neutron skin and that the associated $E1$ matrix elements explain the bulk of the strength \cite{Bra19a, Lan23a, Ina13a}. For semi-magic \nuc{120}{Sn} $(Z=50, N=70)$ \cite{Wei21a} and doubly-magic \nuc{208}{Pb} $(Z=82, N=126)$ \cite{Spi20a}, a comparison of experimental data and theoretical predictions indeed support that their low-lying $1^-$ states are dominantly of neutron 1p-1h (or one-phonon) character, and that complex configurations only start to contribute significantly at higher excitation energies and towards the isovector giant dipole resonance (IVGDR). 

Yet, the importance of the coupling of 1p-1h or two-quasiparticle (2qp) states to more complex configurations, like multiphonon or multiparticle-multihole (mp-mh) excitations, to correctly describe the $E1$ strength fragmentation was repeatedly pointed out \cite{Sav11a, Tso16a, Lit19a, Avi20a, Lan23a, Mue24a}. This begs the question of whether there are regions of the nuclear chart where complex configurations could dominate the wavefunctions of the low-lying $1^-$ states already at significantly lower excitation energies. Hauser-Feshbach codes like \textsc{talys} \cite{talys}, that are used to provide the nuclear-physics input for nucleosynthesis network calculations, typically only consider $E1$ strengths calculated at the level of the quasiparticle random phase approximation (QRPA)\cite{Gor25a}, which does not include complex configurations and might miss important structure changes.

In this letter, using the example of semi-magic \nuc{50}{Ti}, we will provide evidence that the microscopic structure of the low-lying $1^-$ states might indeed depend on the location on the nuclear chart or, more generally, on shell structure. To study the $1^-$ states, we combined new data from one-neutron transfer $(d,p)$ and real-photon scattering $(\gamma,\gamma')$ experiments with previously reported data from inelastic electron scattering. We compare the spectroscopic strengths and reduced electric dipole, $B(E1;0^+_1 \rightarrow 1^-_i)$, strengths to predictions coming from the energy-density functional plus quasiparticle-phonon model theory (EQPM) \cite{Tso16a, Soloviev} and the relativistic equation of motion method (REOM$^3$) \cite{Lit19a, Lit22a, Lit23a}.

\begin{figure*}
    \centering
    \includegraphics[width=1\linewidth]{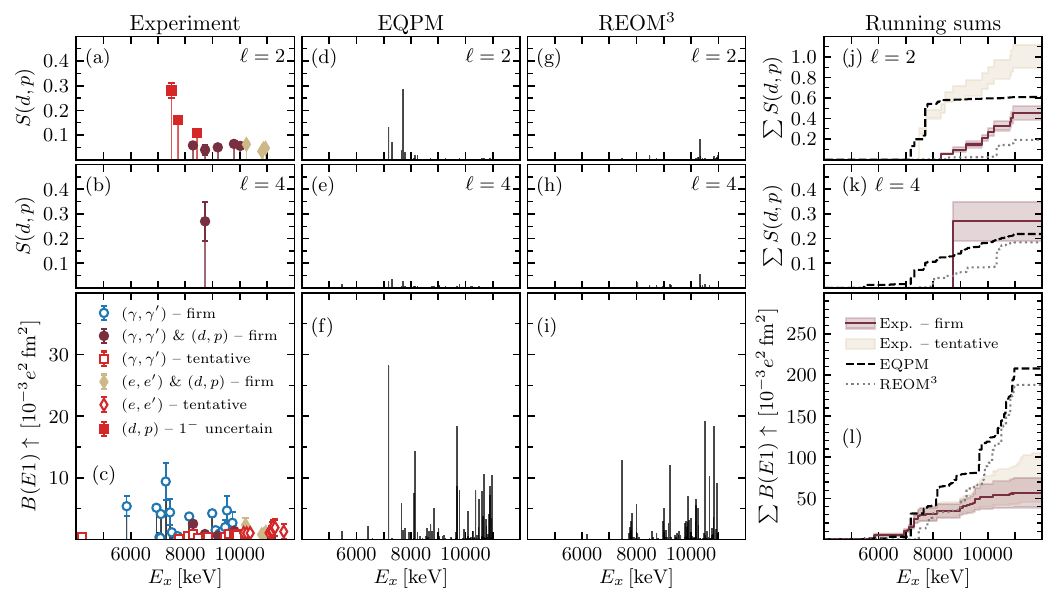}
    \caption{Experimental data from $(d,p)$, $(\gamma,\gamma')$, and $(e,e')$ compared to theoretical predictions obtained with the EQPM and REOM$^3$. (a) spectroscopic factors, $S(d,p)$, determined from the $(d,p)$ cross sections for the $(1f_{7/2})^{-1}(2d_{5/2})^{+1}$ $(\ell=2)$ neutron 1p-1h configuration. (b) the same but for the $(1f_{7/2})^{-1}(1g_{9/2})^{+1}$ $(\ell=4)$ configuration. (c) $B(E1;0^+_1 \rightarrow 1^-_i)$ strengths determined from $(\gamma,\gamma')$ and $(e,e')$. (d)--(i) EQPM and REOM$^3$ predictions for the corresponding quantities. (j) and (k) running sums of the spectroscopic factors and (l) the $B(E1;0^+_1 \rightarrow 1^-_i)$ strengths measured and calculated up to $S_n$. The experimental data (solid line) is shown with the $1\sigma$ uncertainty band. Data including tentative assignments are shown with a faded band. EQPM (dashed line) and REOM$^3$ (dotted line) predictions for the running sums are presented, too. Note that the tentative strengths in panels (j) and (l) include different states. In panel (j), the tentative sum includes the states, where it is not clear whether the $1^-$ states, firmly identified in $(\gamma,\gamma')$, were populated in $(d,p)$ [red squares with error bars in panel (a)]. In panel (l), the sum including tentative assignments refers to states for which a $J^{\pi} = 1^-$ assignment could not be conclusively established from the experimental data [red open squares with error bars and red open diamonds with error bars in panel (c)].}
    \label{fig:e1_01}
\end{figure*}

{\it Experimental details.} The experimental data were obtained from a $\nuc{49}{Ti}(d,p)\nuc{50}{Ti}$ experiment performed at the John D. Fox Superconducting Linear Accelerator Laboratory of Florida State University with the Super-Enge Split-Pole Spectrograph (SE-SPS) \cite{spi24a} and a beam energy of $E_d = 16$ MeV, and two $(\gamma,\gamma')$ experiments performed at the Darmstadt High Intensity Photon Source (DHIPS) of the Technical University of Darmstadt \cite{Son11a} and at the High Intensity $\gamma$-ray Source (HI$\gamma$S) of the Triangle Universities Nuclear Laboratory (TUNL) \cite{Wel09a}. Experimental details have already been reported in Refs.\,\cite{Kel26a, Kel26b, Gay16a} and we refer the reader to these references. Experimentally measured $(d,p)$ and $(\gamma,\gamma')$ spectra, as well as angular distributions and analyzing powers were presented in our previous work on \nuc{50}{Ti} \cite{Kel26a, Kel26b}. Details on reactions with real photons can be found in the review article\,\cite{zil22a}. To identify $J^{\pi} = 1^-$ states, we used the same criteria that were successfully used in our previous studies combining $(d,p)$ and $(\gamma,\gamma')$ experiments \cite{Spi20a, Wei21a, Spi23a, Spi25b, Kel26a}. For higher-lying states, i.e., $E_x > 10$\,MeV, we also used information from previous $(e,e')$ experiments \cite{Sob85a}, as the end-point energy for the present $(\gamma,\gamma')$ experiment with bremsstrahlung was 9.7\,MeV\,\cite{Kel26a, Gay16a}. Some additional information is provided in the supplemental material \cite{suppl}.

{\it Discussion and results.} The spin-parity assignment of the \nuc{49}{Ti} ground state is $J^{\pi} = 7/2^-$ \cite{NDS49}. As \nuc{49}{Ti} has 27 neutrons, it is likely that its ground-state configuration is dominated by a neutron hole in the $1f_{7/2}$ orbital. The small occupation of the $2p_{3/2}$ orbital in the \nuc{50}{Ti} ground state, deduced from neutron-removal reactions \cite{And69a, Pla70a, For78a}, supports this assumption. We, therefore, expect that $J^{\pi} = 1^-$ states of \nuc{50}{Ti} are populated in the $(d,p)$ reaction because of neutron $(1f_{7/2})^{-1}(1g_{9/2})^{+1}$ and $(1f_{7/2})^{-1}(2d_{5/2})^{+1}$ 1p-1h components in their wavefunction. The neutron 1p-1h configurations are identified based of their characteristic $(d,p)$ angular distributions, corresponding to angular momentum transfers of $\ell =4$ and $\ell=2$, respectively. The corresponding $2d_{3/2}$ and $1g_{7/2}$ spin-orbit partners are expected at higher excitation energies as briefly discussed in \cite{Spi25a, Spi25b, Spi23a, Mai93a} and references therein. By performing Adiabatic Distorted Wave Approximation (ADWA) calculations with the computer code \textsc{fresco} \cite{fresco} and using the global optical model parameters of Ref.\,\cite{Kon03a}, we can fit the predicted angular distribution to the experimental distribution using $\chi^2$ minimization. This procedure allows us to determine the model-dependent spectroscopic factors, $S$, as described in Ref.\,\cite{Kel26b}, which quantify the overlap of the excited state wavefunction with the assumed single-particle configuration. We showed that the determined spectroscopic strength distributions closely resemble the distributions of experimentally measured angle-angle integrated cross sections and that the single-particle strength is fragmented in \nuc{50}{Ti} \cite{Kel26b}.

The experimental results are presented in Fig.\,\ref{fig:e1_01}. The distribution of spectroscopic factors, $S(d,p)$, for the $(1f_{7/2})^{-1}(2d_{5/2})^{+1}$ $(\ell=2)$ and $(1f_{7/2})^{-1}(1g_{9/2})^{+1}$ $(\ell =4)$ configurations, determined from the experimental $(d,p)$ cross sections and for $1^-$ states only, are presented in Figs.\,\ref{fig:e1_01}\,(a) and \ref{fig:e1_01}\,(b), respectively. The distribution of reduced transition strength, $B(E1;0^+_1 \rightarrow 1^-_i)$, determined from the $(\gamma,\gamma')$ and $(e,e')$ data, is displayed in Fig.\,\ref{fig:e1_01}\,(c). The running sums of the spectroscopic and $B(E1)$ strengths were added to Figs.\,\ref{fig:e1_01}\,(j), (k), and (l). The three states highlighted with a tentative assignment in Fig.\,\ref{fig:e1_01}\,(a) [solid squares with error bars] are considered tentative as their excitation energies, determined from the $(d,p)$ data, do not agree within $1\sigma$ with the ones determined from $(\gamma,\gamma')$. They agree within $2\sigma$. They would contribute an additional 0.55(5) to the sum, which is shown with a faded band in Fig.\,\ref{fig:e1_01}\,(j). Without their contribution, the summed spectroscopic strength for the $(1f_{7/2})^{-1}(2d_{5/2})^{+1}$ neutron 1p-1h configuration is $\sum S(d,p) = 0.46(7)$ up to the neutron-separation threshold, $S_n = 10.93$\,MeV \cite{ensdf}, and is fragmented among nine excited $1^-$ states. This spectroscopic strength agrees better with the general reduction of the $\ell=2$ strength observed around $N=28$ \cite{Spi25a, Kel26b} and the expectation that more of the strength should be observed with increasing neutron number \cite{Spi23a, Spi25b}. In stark contrast to the $\ell =2$ strength, we only observed one $1^-$ state that carries any $\ell=4$ strength, i.e., that has a $(1f_{7/2})^{-1}(1g_{9/2})^{+1}$ neutron 1p-1h component in its wavefunction. This is the state observed at 8726(8)\,keV in the $(d,p)$ experiment [8720.3(8)\,keV in $(\gamma,\gamma')$ and 8720(20)\,keV in $(e,e')$]. In fact, it was populated through a mixed $\ell = 2+4$ angular momentum transfer. The spectroscopic factor for the $(1f_{7/2})^{-1}(2d_{5/2})^{+1}$ component is 0.04(2), while it is 0.27(8) for the $(1f_{7/2})^{-1}(1g_{9/2})^{+1}$ component. The spectroscopic factor for the $\ell = 4$ component agrees with those of states that were strongly populated in $(d,p)$ in this mass region and have $J \neq 1$ \cite{Spi25a, Kel26b}.

Based on a comparison of Figs.\,\ref{fig:e1_01}\,(a), (b), and (c), we see that many more $1^-$ states exist below $S_n$ than were observed in the $(d,p)$ reaction. This is different than for doubly-magic \nuc{208}{Pb} where basically all known $1^-$ states were populated in $(d,p)$ \cite{Spi20a}, meaning that the relevant neutron 1p-1h configurations were part of their wavefunctions. Based on this observation for \nuc{50}{Ti}, we can, thus, already claim that configurations different from the two single-particle configurations discussed above must contribute to the states' wavefunctions. The $B(E1)$ strength is also fragmented among several $1^-$ states, with none of the states standing out particularly, see Fig.\,\ref{fig:e1_01}\,(c). We note that five $1^-$ states were observed in both the $(\gamma,\gamma')$ and $(e,e')$ reaction, as for these the excitation-energy ranges of the experiments overlapped. The determined $B(E1)$ strengths are consistent. See the supplemental material \cite{suppl}. The $(e,e')$ data does not rely on knowing the $\gamma$-decay branching ratios for a given state to determine the $B(E1;0^+_1 \rightarrow 1^-_i)$ strength. For the states observed with both probes, the agreement proves that missed $\gamma$-decay branching does not distort the experimental results significantly. For firm $1^-$ states, observed as discrete states, the summed $B(E1)$ strength is $57(18) \times 10^{-3}$\,$e^2$fm$^2$ up to $S_n$. Considering tentative assignments in \nuc{50}{Ti}, the upper limit for the summed strength is $88 \times 10^{-3}$\,$e^2$fm$^2$ up to $S_n$, which is consistent with the total strength of $80(8) \times 10^{-3}$ $e^2$fm$^2$ reported for \nuc{48}{Ca} up to 10\,MeV \cite{Der14a}. The $1^-$ states of \nuc{50}{Ti} firmly observed in $(d,p)$ contribute with $9(5) \times 10^{-3}$\,$e^2$fm$^2$, i.e., 17(10)\,\% of the total $B(E1)$ strength of firmly assigned $1^-$ states. Including the three questionable states brings that fraction up to 20(12)\,\%. The $B(E1)$ strength distributions and summed strengths for the stable $N=28$ isotones, including the data of Refs. \cite{Der14a, Shi17a, Wil18a, Sch20a}, are compared in the supplement \cite{suppl}.

\begin{figure}[t]
    \centering
    \includegraphics[width=1.0\linewidth]{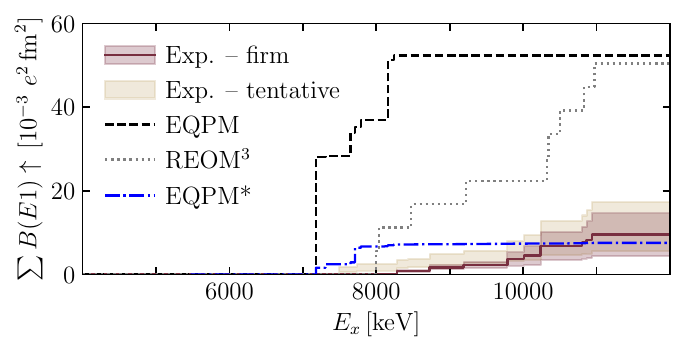}
    \caption{Running sum of $B(E1;0^+_1 \rightarrow 1^-_i)$ strength for $1^-$ states where either the spectroscopic factor for the $(1f_{7/2})^{-1}(2d_{5/2})^{+1}$ or $(1f_{7/2})^{-1}(1g_{9/2})^{+1}$ neutron 1p-1h components are larger than 0.01. In addition, the running sum of the $B(E1)$ strength as predicted by the EQPM is shown if only the $(1f_{7/2})^{-1}(2d_{5/2})^{+1}$ $E1$ matrix element was considered (EQPM$^{*}$). The experimental data are shown for states observed in $(d,p)$. The faded band includes the three questionable states mentioned in the text.}
    \label{fig:e1_02}
\end{figure}

We now turn to the comparison between experiment and theory. The predictions of the EQPM and REOM$^3$ theories are displayed in Fig\,\ref{fig:e1_01}. We sketched in Ref. \cite{Kel26b} how spectroscopic factors are calculated. As in experiment, the models predict the $(1f_{7/2})^{-1}(2d_{5/2})^{+1}$ strength to be fragmented, see Figs.\,\ref{fig:e1_01}\,(d) and (g). The predictions for the summed spectroscopic strength up to $S_n$ are very different though, see Fig.\,\ref{fig:e1_01}\,(g). While the EQPM predicts 0.61, the REOM$^3$ expects only 0.19. The EQPM also expects the strength at appreciably lower energies than the REOM$^3$. The experimental data, when excluding the questionable states, falls between the two model predictions. This result for the $1^-$ states is consistent with the picture obtained for the entire $\ell =2$ strength, which we reported on in Ref. \cite{Kel26b}. For the $(1f_{7/2})^{-1}(1g_{9/2})^{+1}$ neutron 1p-1h strength, both models predict a significant level of fragmentation and comparable summed spectroscopic strengths; 0.19 for the REOM$^3$ and 0.22 for the EQPM. These summed spectroscopic strengths agree with experiment, even though the experimental $\ell=4$ strength is clearly not as strongly fragmented as predicted; see Figs.\,\ref{fig:e1_01}\,(b), (e), (h), and (k). Therefore, based on this comparison, we can claim that the $\ell =2$ and $\ell =4$ strengths get fragmented differently among the $1^-$ states and that the two models considered in this letter are not fully capturing the mechanisms \cite{Sol80a, Sol87a, Soloviev, Bor81a, Gal88a} proposed to drive this strength fragmentation.

For the $B(E1)$ strength, both models predict significantly more strength up to $S_n$ than experimentally observed, see Fig.\,\ref{fig:e1_01}\,(l). The agreement up to $E_x = 9.8$\,MeV, i.e., roughly up to the end-point energy of the $(\gamma,\gamma')$ experiment is reasonable though. The REOM$^3$ predicts $67\times 10^{-3}$\,$e^2$fm$^2$ and the EQPM $109\times 10^{-3}$\,$e^2$fm$^2$. Experimentally, $52(15)\times 10^{-3}$\,$e^2$fm$^2$ are measured for firm $1^-$ assignments, with an upper limit of $74\times 10^{-3}$\,$e^2$fm$^2$ when including tentative assignments up to 9.8\,MeV. Above 10\,MeV, both models predict a significant strength increase; see Fig.\,\ref{fig:e1_01}\,(l). As stated earlier, above 10 MeV, we rely on the previously reported $(e,e')$ data \cite{Sob85a}. This data was reevaluated in light of the new $(d,p)$ data and allowed us to identify additional $1^-$ states up to $S_n$. We see that, for firm and experimentally resolved $1^-$ states, we do not observe a significant strength increase up to $S_n$. Including states, for which the multipolarity could not be unambiguously determined from either the $(e,e')$ data or by using additional complementary data, also provides no experimental evidence for the predicted increase; see Fig.\,\ref{fig:e1_01}\,(l). Summed strengths in the other $N=28$ isotones do not support a significant strength increase either; see the supplemental material \cite{suppl}.

\begin{figure}[t]
    \centering
    \includegraphics[width=0.99\linewidth]{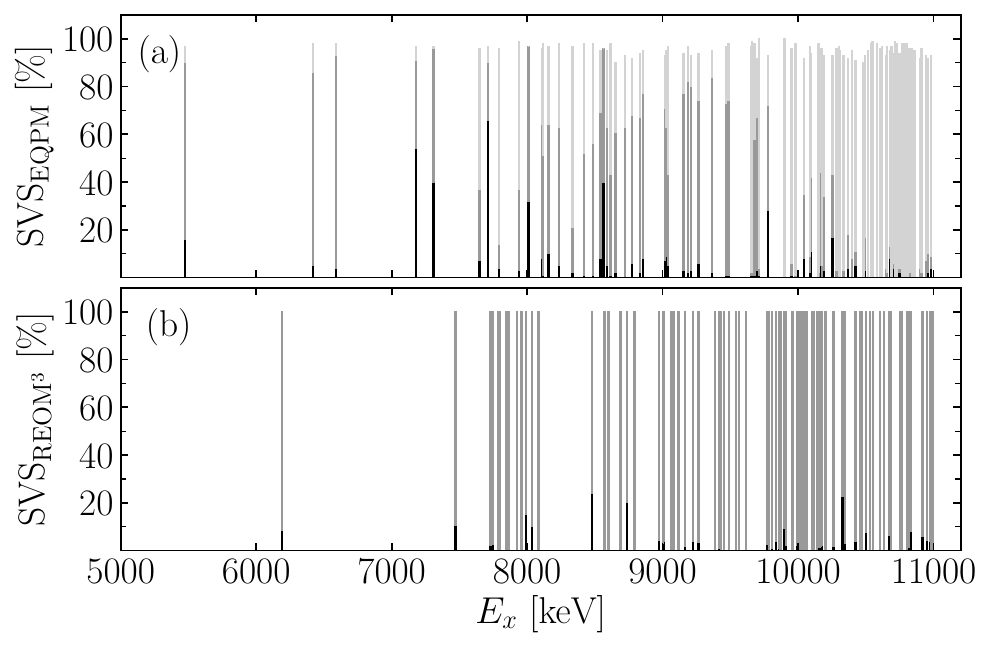}
    \caption{State-vector structure (SVS) for $1^-$ states predicted by the (a) EQPM and (b) REOM$^3$. In panel (a), the decomposition of SVS into one-phonon (black), two-phonon (darker grey), and three-phonon components (lighter gray) is shown. In panel (b), 2qp components are shown in black. The remaining 2qp+phonon and 2qp+2phonon components, grouped together, are shown in darker grey.}
    \label{fig:e1_03}
\end{figure}

\begin{figure*}[t]
    \centering
    \includegraphics[width=0.99\linewidth]{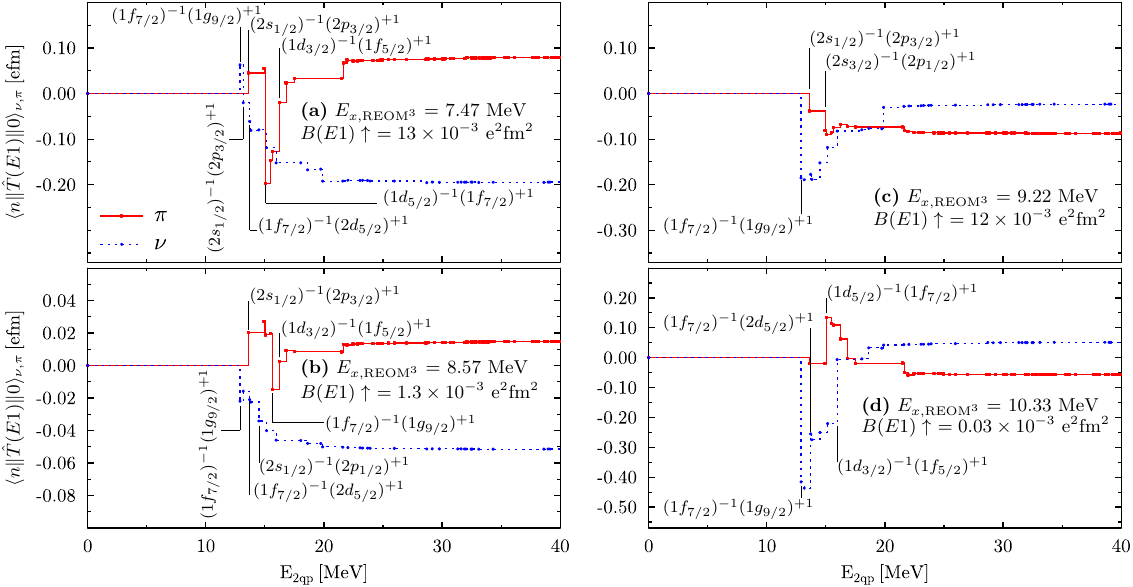}
    \caption{Running sum of $E1$ matrix elements, $\langle n \| \hat{T}(E1) \|0 \rangle$, for the (a) 7.47-, (b) 8.57-, (c) 9.22-, and (d) 10.33-MeV states predicted by the REOM$^3$ and shown separately for proton (red, solid line) and neutron (blue, dashed line) 2qp excitations. The most relevant 2qp excitations are indicated. See text for further discussion.}
    \label{fig:e1_05}
\end{figure*}

As stated above, the $1^-$ states firmly observed in $(d,p)$ contribute 17(10)\,\% of the total $B(E1)$ strength. We calculated this contribution with the REOM$^3$ and EQPM for states predicted to have $S(d,p) > 0.01$ for either the $(1f_{7/2})^{-1}(2d_{5/2})^{+1}$ or $(1f_{7/2})^{-1}(1g_{9/2})^{+1}$ neutron 1p-1h component. In reasonable agreement with data, the REOM$^3$ predicts a contribution of 30\,\% and the EQPM of 25\,\%. However, as shown in Fig.\,\ref{fig:e1_02}, the models also significantly overestimate the $B(E1)$ strengths of states with these two components, unlike in proton-magic $^{120}$Sn where theory agreed with experiment for states populated in the $^{119}$Sn$(d,p)^{120}$Sn reaction \cite{Wei21a}. Interestingly, the total $B(E1)$ strength predicted by the EQPM for \nuc{50}{Ti} if only the neutron $(1f_{7/2})^{-1}(2d_{5/2})^{+1}$ matrix element was considered would agree better with data than if all contributions to the $B(E1)$ strength were considered; see Fig.\,\ref{fig:e1_02} (blue, dashed-dotted line). While possibly being accidental, this may indicate that the model overestimates the complexity of the populated states, consistent with the discrepancy in the fragmentation of the $l=4$ strength. Obviously, many more $1^-$ states were observed in $(\gamma,\gamma')$ and $(e,e')$ than were populated in the $(d,p)$ reaction, though. Their structure might be very different.

To study the structure of the $1^-$ states further, we analyzed their state-vector structure (SVS) with regards to one-, two-, and three-phonon contributions in the EQPM, and 2qp, 2qp$\otimes$phonon, and 2qp$\otimes$2phonon configurations in the REOM$^3$. The picture obtained for neutron-magic \nuc{50}{Ti}, see Fig.\,\ref{fig:e1_03}, is markedly different than for proton-magic \nuc{120}{Sn} \cite{Wei21a} and doubly-magic \nuc{208}{Pb} \cite{Spi20a}. For the latter two, some of us reported that the $1^-$ states in the PDR region are dominated by neutron 1p-1h or neutron one-phonon excitations. More complex structures, also including proton excitations, only started contributing significantly at ``higher'' excitation energies. In the $N=28$ isotone \nuc{50}{Ti} with an open proton shell ($Z=22$), multiphonon configurations dominate the $1^-$ wavefunctions already at lower energies, with sizable one-phonon (or 2qp) contributions for only a very small number of states (shown with black bars in Fig.\,\ref{fig:e1_03}). These theoretical findings do, thus, not support that most $1^-$ states of a possible PDR are of simple neutron 1p-1h or one-phonon character at the $N=28$ shell closure.

Because of the open proton shell, possible cancellation effects might be more pronounced in \nuc{50}{Ti} than in previous studies of mostly proton-magic nuclei \cite{Roc12a, Bra19a, Spi20a, Lan23a}. To study these, we looked at the individual proton and neutron 1p-1h (or 2qp) contributions to the $E1$ matrix elements of four representative $1^-$ states predicted by the REOM$^3$; see Fig.\,\ref{fig:e1_05}. We chose a $1^-$ state at 7.47 MeV [Fig.\,\ref{fig:e1_05}\,(a)], which has the largest $B(E1)$ strength below 8 MeV, a state at 8.57 MeV [Fig.\,\ref{fig:e1_05}\,(b)], which is an example of a state with weak $B(E1)$ strength, the 9.22-MeV state [Fig.\,\ref{fig:e1_05}\,(c)], which has one of the largest $B(E1)$ strengths above 8\,MeV, and the 10.33-MeV state [Fig.\,\ref{fig:e1_05}\,(d)], which has the largest predicted $(1f_{7/2})^{-1}(2d_{5/2})^{+1}$ spectroscopic factor but a comparably small $B(E1)$ strength. While one can see in Fig.\,\ref{fig:e1_05} that at least one of the neutron $(1f_{7/2})^{-1}(1g_{9/2})^{+1}$ or $(1f_{7/2})^{-1}(2d_{5/2})^{+1}$ matrix elements associated with neutron 2qp configurations probed with the $(d,p)$ reaction are among the largest, the overall $E1$ matrix element, $\langle n \| \hat{T}(E1) \|0 \rangle$, for the states studied results from many -- and often small -- contributions of several 2qp excitations of both protons and neutrons. In addition, there are significant cancellation effects between the different 2qp contributions, with the overall proton and neutron $E1$ matrix elements acquiring different signs in three of the four cases. Only for the 9.22-MeV, $1^-$ state, the REOM$^3$ predicts the proton and neutron contributions to be coherent. Interestingly though, all other neutron 2qp contributions almost entirely cancel out the large $(1f_{7/2})^{-1}(1g_{9/2})^{+1}$ $E1$ matrix element for this state; see Fig.\,\ref{fig:e1_05}\,(c). Yet, the coherence between proton and neutron matrix elements leads to one of the largest $B(E1)$ strengths below $S_n$. 

We also see for all states that 2qp excitations involving proton and neutron orbitals from below the $1f_{7/2}$ orbital, i.e., from the $sd$ shell, are important to understand the generation of low-lying $E1$ strength in $fp$-shell nuclei. Deep-hole states in the $sd$ shell are expected to exhibit a broad fragmentation of the associated spectroscopic strength and may mix strongly with complex configurations involving proton excitations \cite{Sol80a, Bor81a, Sol87a, Soloviev, Gal88a}. In $^{50}$Ti, proton excitations dominate the low-lying spectrum because of the $(\pi:1f_{7/2})^2$ open proton shell configuration and contribute substantially to the lowest $2^+$ and $3^-$ vibrational states \cite{Kra88a, Den88a}, while neutron contributions from the $fp$ shell and higher orbitals are negligible \cite{Kel26b}. REOM$^3$ and EQPM calculations support this picture, predicting proton-dominated $2_1^+$ and $3_1^-$ phonons due to proton pairing. This contrasts with neutron pairing in $^{120}$Sn $(Z=50, N=70)$ and the absence of pairing in doubly magic $^{208}$Pb $(Z=82, N=126)$.

{\it Conclusions.} In this letter, we presented data from two new experiments, $(\gamma,\gamma')$ real-photon scattering and $(d,p)$ one-neutron transfer, performed to study the low-lying $E1$ strength in semi-magic \nuc{50}{Ti}. This $N=28$ isotone is located in a region where the dipole-type neutron-skin mode has been proposed to develop \cite{Rie19a}. We showed that 46(7)\% of the neutron $(1f_{7/2})^{-1}(2d_{5/2})^{+1}$ 1p-1h strength is fragmented over nine $1^-$ states in \nuc{50}{Ti}, while 27(8)\% of the expected sum-rule strength for the $(1f_{7/2})^{-1}(1g_{9/2})^{+1}$ configuration was observed to be concentrated in a single $1^-$ state with no further fragments detected below $S_n$. These observations possibly hint at a scenario where a significant amount of the spectroscopic strength is being pushed to energies higher than $S_n$ as also discussed in \cite{Kel26b}. When inspecting the isovector $B(E1)$ strengths of those $1^-$ states observed with the $(d,p)$ reaction, we found that their contribution to the overall strength amounts to at most 20(12)\%, highlighting that other configurations must have a more significant impact on the $B(E1)$ strength in \nuc{50}{Ti}. To gain more insight, the new data were compared to predictions of the EQPM and REOM$^3$. In agreement with experiment, both models predicted that states with spectroscopic factors larger than 0.01 for the two configurations probed in the $(d,p)$ reaction contribute less than 30\% of the total $B(E1)$ strength. In contrast to earlier predictions for proton-magic \nuc{120}{Sn} \cite{Wei21a} and doubly-magic \nuc{208}{Pb} \cite{Spi20a}, both models agree that multiphonon configurations dominate the wavefunctions of the low-lying $1^-$ states in neutron-magic \nuc{50}{Ti}, thus not supporting that a possible PDR in this mass region is of simple neutron 1p-1h or one-phonon character. The coupling of low-energy proton 2qp states and associated phonons with proton and neutron 2qp excitations involving deep-hole states in the $sd$ shell leads to the appearance of more complex structures at lower energies in the open proton shell nucleus \nuc{50}{Ti}. The results of this letter, therefore, provide further evidence that the structure of the low-lying $1^-$ states is not universal across the nuclear chart. In fact, it might strongly depend on the location on the nuclear chart and on shell structure, i.e., whether a subspecies is filling a magic shell or not.

{\it Acknowledgments.} This work was supported by the U.S. National Science Foundation under Grant Nos. PHY-2012522 (FSU), PHY-2412808 (FSU), PHY-2209376 (WMU), and PHY-2515056 (WMU), and by the U.S. Department of Energy, Office of Science, Office of Nuclear Physics under Award No. DE-FG02-97ER41033 (Duke U.). This work was also supported by the Deutsche Forschungsgemeinschaft (DFG, German Research Foundation) under project-ID 499256822 - GRK 2891 ``Nuclear Photonics'', and by project ELI-RO/DFG/2023\_001 ARNPhot funded by the Institute of Atomic Physics, Romania. Parts of this work were carried out under the contract PN 23.21.01.06 sponsored by the Romanian Ministry of Research, Innovation and Digitalization and partially supported by ELI-RO-RDI-2024-AMAP of the Romanian Government. A target provided by the Center for Accelerator Target Science at Argonne National Laboratory was used in this work. The authors thank Simela Aslanidou, Jakob Beller, Vera Derya, Ralph Kern, Andreas Krugmann, Bastian L{\"o}her, Laura Mertes, Thomas M{\"o}ller, Philipp Ries, Christopher Romig, Johannes Wiederhold, Julius Wilhelmy, and Markus Zweidinger for their support during data taking.

{\it Data availability.} The data are not publicly available. The data are available from the authors upon reasonable request.

\bibliography{references}% Produces the bibliography via BibTeX.

\end{document}